# Inclusive governance for language as digital public infrastructure: A case study of the proposed Kenya language corpus framework

*Melissa Omino, Leonida Mutuku, Loise Mboo, Lilian Wanzare & Mark Irura*

## Executive summary

The global artificial intelligence (AI) ecosystem is increasingly dependent on vast repositories of language data, yet the governance structures that oversee this data collection have remained persistently extractive, replicating long-standing patterns of colonial knowledge extraction to the detriment of linguistically diverse and historically marginalised communities. This paper investigates how a national language corpus can be governed as just digital public infrastructure (DPI) through a detailed case study of the proposed Kenya language corpus (KLC) framework. Drawing on qualitative, participatory research conducted through key informant interviews and focus group discussions with over 50 stakeholders from academia, government, the private sector, civil society, and language communities between October and December 2025, the paper applies a dual analytical lens comprising sociotechnical systems theory and data justice scholarship to interrogate how power, ownership, and benefit are structured within language data ecosystems.

The study finds that just linguistic DPI requires, at minimum, four foundational pillars: a multistakeholder governance council with deliberate power sharing that seats language communities as primary decision makers; a contextually refined digital public goods definition that augments standard openness criteria with pro-local bias, sovereign technical stacks, and active redress of historical marginalisation; tiered, enforceable sanctions linked to national statutory bodies; and sustainability mechanisms that reconcile public funding with value attribution to ensure commercial benefits are repatriated to contributing communities. The KLC framework thereby posits that building equitable AI begins not with algorithms but with governance, specifically inclusive, community custodial governance of foundational data assets as a prerequisite for sovereign digital public infrastructure.

## Introduction

In the contemporary global economy, language data has become a foundational resource for artificial intelligence (AI), powering systems ranging from machine translation and speech recognition to large language models and conversational agents. Yet the methods by which this data is acquired have largely reproduced, and in some cases intensified, patterns of extraction that critical theorists have long associated with colonial epistemology. Web scraping pipelines harvest text from the internet without meaningful consent; research collaborations collect speech data under terms that leave communities with little ongoing control or economic benefit; and the resulting AI systems, when deployed, frequently perform poorly on the very languages and dialects of the communities whose data enabled their creation. Franklin (2021) described this dynamic as informatic capitalism, a regime in which language is treated as a mere raw material to be mined, processed, and sold, with value accruing primarily to the extractors rather than to the communities whose cultural expression the data represents.

For Kenya, a nation of approximately 54 million people speaking roughly 68 distinct languages, this dynamic presents both an urgent challenge and a historic opportunity. The challenge is clear: without co-ordinated investment in governed, community-centred language data infrastructure, Kenya’s linguistic heritage risks becoming further entrenched in what linguists call a low-resource status, a designation that, as Harrison (2007) noted, correlates strongly with the extinction of human knowledge systems. The opportunity is equally clear: as a continental leader in mobile technology adoption, AI research, and policy innovation, Kenya is exceptionally well positioned to pioneer an alternative model of language data governance that places sovereignty, equity, and community stewardship at its centre.

It is in this context that the Kenya language corpus (KLC) initiative was developed. Originating from earlier corpus building efforts under the Kencorpus project, which produced text and speech datasets for Kiswahili, Dholuo, and Luhya between 2021 and 2024 (Wanjawa et al., 2023; Mbogho et al., 2025), the KLC framework represents a qualitative leap from data collection to data governance.

> Rather than simply assembling a larger corpus, the KLC framework attempts to answer a foundational question: how can a national language corpus be designed, governed, and sustained in ways that embed data justice, economic equity, and inclusion by design, thereby resisting extractive data practices and ensuring community sovereignty in the AI value chain?

This paper presents the KLC framework as a case study in the governance of linguistic digital public infrastructure (DPI), drawing on original qualitative research conducted with over 50 stakeholders across government, academia, the private sector, civil society, and language communities. After situating the research in the broader theoretical literature on data justice and informatic capitalism, the paper details the methodological approach, presents the framework’s key governance innovations, and draws out the implications for policy, practice, and future research.

## Theoretical framework: Data justice, linguistic digital public infrastructure, and the limits of openness

The KLC framework is grounded in an emerging body of scholarship at the intersection of data justice, critical linguistics, and the governance of DPI. Three theoretical contributions are particularly generative for the analysis presented here.

### *Informatic capitalism and epistemic violence*

Franklin’s (2021) concept of informatic capitalism describes the structural dynamics by which digital platforms accumulate value from the unpaid or undercompensated data contributions of individuals and communities. Applied to language, this framework reveals how training datasets assembled from web scraped text effectively privatise the collective intellectual and cultural labour of language communities without consent, attribution, or material benefit. The consequences are not merely economic. Birhane (2021a) argued that AI systems trained on such data reproduce and amplify historical inequalities, perpetuating what she termed algorithmic injustice: systematic patterns of misrecognition, misrepresentation, and exclusion that mirror the epistemic violence of colonialism. When an automatic speech recognition system fails to understand a Dholuo speaker or a machine-translation model produces decontextualised, culturally inappropriate output in Gĩkũyũ, the harms are not random errors but structurally determined failures rooted in the conditions of data production.

Lane (2011) extended this analysis to the domain of representation, arguing that the power to define how a community’s knowledge is documented and interpreted is itself a form of political power. In corpus linguistics, this translates into a critique of what Cameron et al. (1992) called the on model of research, that is, research conducted on communities as objects of study rather than with and for them as participants and beneficiaries. Even well-intentioned corpus projects that consult community members frequently replicate extractive logics when they fail to cede meaningful control over how data is collected, annotated, accessed, and monetised.

### *Data justice and community custodianship*

Against the extractive paradigm, scholars working in the tradition of data justice have developed alternative frameworks centred on communities as the primary rights holders of data generated from or about them. Abebe et al. (2020) traced the ways in which narratives about data sharing in African contexts have historically served the interests of international research institutions and technology companies while providing minimal benefit to local communities. They argued for governance models that go beyond informed consent at the point of data collection to include ongoing rights of oversight, revision, and benefit sharing throughout the data lifecycle.

Birhane’s (2021b) work on the impossibility of automating ambiguity reminds us that language is inherently contextual, relational, and contested, qualities that resist the simplifying abstractions required for machine learning but that are essential for authentic cultural representation. This insight underpins the KLC framework’s emphasis on community validation of data quality metrics and the integration of indigenous knowledge systems into annotation guidelines, recognising that what counts as high-quality data is not a technical determination but a cultural and political one.

The concept of custodianship rather than ownership has emerged as a key theoretical contribution in indigenous data governance scholarship. As Furbee (2010) noted in the context of language documentation, the application of individualistic, legalistic property frameworks to communal cultural knowledge is not merely theoretically inappropriate; it is historically associated with colonial dispossession. The KLC framework adopts custodianship as its organising concept, positioning language communities not as owners in the proprietary sense but as stewards with ongoing responsibility for the integrity and appropriate use of their linguistic heritage.

### *Digital public infrastructure and the limits of standard digital public goods definitions*

The concept of digital public goods (DPGs), as defined by the Digital Public Goods Alliance (DPGA, n.d.), provides a useful but ultimately insufficient framework for the governance of a linguistically diverse national corpus. The DPGA definition emphasises openness, specifically open-source licensing, open access, and adherence to the principle of do no harm as the primary criteria for public goods status. While openness is a necessary condition for equitable access, it is not a sufficient condition for data justice. In the absence of additional protections, openness can function as a mechanism for appropriation: making community data freely available for commercial exploitation without any obligation to return value to the communities that produced it.

The KLC framework argues for a contextually refined understanding of DPGs that supplements the standard openness criteria with four additional principles: equitable representation that actively redresses historical marginalisation; pro-local bias that prioritises domestic innovation and capacity building; community custodianship as the primary governance modality; and the framing of linguistic data as a national sovereign asset rather than a generic resource.

## Methodology

The KLC framework was developed through a qualitative, participatory research methodology spanning October to December 2025. Primary data collection involved 47 key information interviews (KIIs) and nine focus group discussions (FGDs) with stakeholders drawn from five sectors: government agencies including the Ministry of Information, Communications and the Digital Economy, the Ministry of Culture, the Kenya Broadcasting Corporation, and the National Museums of Kenya; academia, including researchers from Maseno University, the United States International University Africa, Dedan Kimathi University of Technology, Jomo Kenyatta University of Agriculture and Technology, and Strathmore University; the private sector, including representatives from Safaricom, Google, AI Kenya, and multiple local AI startups; civil society organisations including Ushahidi, the Tony Blair Institute, and the Local Development Research Institute; and, critically, representatives from multiple Kenyan language communities including Dholuo, Luhya, Kalenjin, Kidawida, Maasai, Somali, and Kikuyu communities.

The choice of qualitative methods reflects a deliberate epistemological commitment to understanding the governance requirements of a national language corpus not as a technical optimisation problem but as a sociopolitical challenge requiring the surfacing of divergent interests, power dynamics, and value commitments. Semi-structured interview and discussion guides were designed to explore five thematic pillars: governance and equity; data custodianship, provenance, and value flow; infrastructure and technology; ethics and principles; and usage, impact, and funding.

Data analysis employed a dual framework. Discourse analysis was applied to understand the ideological commitments and power relations embedded in stakeholders’ language, identifying two primary and often competing discursive frames: a sovereignty, equity, and cultural rights frame that positioned the corpus as a national asset requiring state primacy and community control; and a pragmatic governance, market sustainability, and measurable impact frame that emphasised commercial viability, efficiency, and scalability. Thematic analysis was used to systematically organise stakeholder insights into the five thematic pillars, identifying consensus points, areas of tension, and operational requirements that would need to be addressed in the framework design.

The research was complemented by a comparative review of existing national corpora, including the British National Corpus (BNC Consortium, 1994/2007), the American National Corpus (Ide & Suderman, 2004; Reppen & Ide, 2004), the Thai National Corpus (Aroonmanakun et al., 2009), and the CLARIN infrastructure (Hinrichs & Krauwer, 2014), as well as African language data initiatives including the Masakhane corpus project (Nekoto et al., 2020), Kencorpus 1 and 2 (Wanjawa et al., 2023; Mbogho et al., 2025), the Africa Next Voices Project (KenCorpus Consortium, 2025), and the Ghana NLP initiative (Azunre et al., 2021). This comparative analysis helped identify both the lessons and the limitations of existing models for the Kenyan context.

## Context: Kenya’s language data landscape and the imperative for governance

Kenya presents a paradox that is simultaneously a diagnostic of the global challenge and a compelling argument for the KLC initiative. On one hand, the country has a mobile penetration rate of 146% (Communications Authority of Kenya, 2025), and hosts one of Africa’s most vibrant technology ecosystems, with Nairobi recognised as a major AI innovation hub and a growing number of local AI startups developing commercially deployed language applications. On the other hand, the country’s approximately 68 indigenous languages remain profoundly underrepresented in the digital sphere. A systematic survey of the natural language processing (NLP) landscape in Kenya by Amol et al. (2024) revealed that available corpora are characterised by scarcity, fragmentation, and uneven development, with resources heavily concentrated on Kiswahili, English, Dholuo, and a small number of Luhya and Kalenjin varieties.

The consequences of this scarcity are material and cumulative. Languages lacking machine-readable digital corpora cannot support the development of spell checkers, grammar assistants, or sophisticated translation systems. Speech data, essential for building voice interfaces that extend digital access to populations with lower literacy levels, is absent for the overwhelming majority of Kenyan languages. Even Kiswahili, the most digitally developed of Kenya’s languages, possesses resources that fall short of those available for languages such as Arabic, Amharic, or isiZulu. For many communities, available digital data consists of small, domain-specific collections derived from religious texts or limited translated content, datasets insufficient for building robust NLP models and incapable of capturing the dynamic, contextual nature of everyday speech.

This scarcity is compounded by the structural characteristics of the existing data ecosystem. University-led projects have produced datasets for individual languages, but these efforts are underfunded, under-documented, and scattered across repositories without central co-ordination, standardised metadata, or long-term maintenance plans. The result is what Amol et al. (2024) characterised as a patchwork ecosystem: promising individual datasets that collectively fail to constitute a durable infrastructure for language technology development. Without co-ordinated governance, this ecosystem risks perpetuating the very exclusions it seeks to remedy, prioritising data-rich languages, duplicating effort, and leaving endangered languages further behind.

Kenya’s constitutional and policy framework provides a strong normative foundation for a corrective intervention. The Constitution of Kenya (2010) recognises culture as the foundation of the nation, guarantees every person the right to use the language of their choice, and explicitly mandates the state to promote and protect linguistic diversity. Article 11(3)(a) creates a specific obligation for parliament to ensure that communities receive royalties for the use of their cultures and cultural heritage, a provision that applies directly to the commercial use of language data. The Protection of Traditional Knowledge and Cultural Expressions Act (2016) criminalises the misappropriation of community knowledge, including language as a vehicle for that knowledge. Kenya’s National AI Strategy 2025 to 2030 (Republic of Kenya, 2025) further identifies data sovereignty as a foundational pillar of the country’s AI ambitions, explicitly calling for locally governed data infrastructure and the development of AI capabilities for indigenous Kenyan languages.

## Key findings: The KLC governance framework

The analysis of stakeholder consultations and comparative review of existing corpus initiatives yielded four primary governance innovations that constitute the KLC framework’s core contribution to the field.

### *Multistakeholder governance with deliberate power sharing*

The first and most foundational finding is that justice in linguistic DPI requires governance architecture that deliberately redistributes power toward language communities and away from the state and commercial actors who have historically dominated data governance. This finding challenges both the technocratic tendency to treat data governance as primarily a technical challenge and the liberal tendency to treat multistakeholder participation as inherently equitable.

The KLC framework proposes a Data Governance Council with a deliberately weighted seat allocation designed to reflect the moral and epistemic primacy of language communities while maintaining the institutional legitimacy conferred by government and academia. Language communities would hold five to seven rotating seats on the council, constituting the largest single bloc; academic and research institutions would hold two to three seats covering linguistics, computer science, and social sciences; government would hold two seats representing the ministries of information communications technology (ICT) and culture respectively; technical and infrastructure custodians, legal and ethics experts, civil society, and industry would each hold one to two seats. Critically, this is not a consultative model: language community representatives are positioned as primary decision- makers, not advisory voices.

This design reflects Arnstein’s (1969) ladder of citizen participation, which distinguishes between tokenistic forms of participation including manipulation and informing, and genuine forms of citizen power including partnership, delegated power, and citizen control. The KLC framework explicitly rejects what one informant described as ‘consultation theatre’, in which communities are heard but their preferences are routinely overridden by more powerful actors. To operationalise this commitment, the framework includes provisions for staggered term limits of three years with a maximum of two consecutive terms, succession planning requirements, and mechanisms for community-driven review and revision of governance protocols. The governance council’s mandate encompasses four dimensions: quality and rigour, ensuring corpus data meets methodological standards aligned with the Kenya Statistical Quality Assurance Framework; equity and multilingual representation, actively managing the inclusion of low- resource languages for preservation alongside majority languages; infrastructure sovereignty, mandating local hosting and setting technical standards for interoperability with other digital public infrastructures; and provenance and value flow, implementing a proof of attribution model that traces data back to source communities and provides the technical backbone for a royalties model when the corpus generates commercial value.

### *A contextually refined digital public goods definition*

The second key finding concerns the inadequacy of standard DPG definitions for governing a linguistically and culturally specific national asset. Stakeholder consultations revealed significant anxiety about the implications of committing to a generic DPG model. Several informants noted that openness in the absence of protective mechanisms could function as a vector for the very extractive practices the KLC initiative is designed to resist: a well-resourced international technology company could access openly licensed Kenyan language data, use it to train proprietary models, and deploy those models in the Kenyan market in competition with local startups, without any obligation to contribute financially to the communities whose data enabled the models.

The KLC framework responds to this concern by developing a contextually refined DPG definition that supplements the DPGA’s standard criteria with four additional principles.

> The principle of equitable representation moves beyond simple equality to actively redress historical inequalities, ensuring that languages with fewer speakers and less political power receive proportionally greater investment and attention.

The principle of pro-local bias, drawn from Kenya’s National

AI Strategy (Republic of Kenya, 2025), establishes rules that actively favour domestic innovation, for example by providing preferential licensing terms to Kenyan startups and mandating a right of first use for Kenyan researchers before international entities can access restricted datasets.

The principle of national asset-framing positions the KLC not merely as a resource available to anyone with internet access but as sovereign infrastructure essential to Kenya’s digital self- determination. This framing has important practical implications: it provides a justification for government funding as a public infrastructure investment rather than discretionary spending; it supports the application of data localisation requirements; and it grounds the legal argument for community royalties under Article 11(3)(a) of the Constitution of Kenya (2010). The principle of community custodianship is discussed in the preceding section.

The framework also addresses the governance of licensing at the level of specific datasets and tools. Rather than adopting a single licence model, it proposes a tiered licensing architecture that includes Open Responsible AI Licences (RAIL) for most research uses, granting open access while attaching enforceable ethical use conditions that prohibit use in surveillance, hate speech generation, or discriminatory profiling; the Nwulite Obodo Open Data Licence (NOODL), developed specifically for African data contexts, which grants use rights while requiring benefit to the contributing community (Okorie & Omino, 2025); copyleft licences for core platform code to prevent privatisation of foundational infrastructure; and more restrictive licensing for culturally sensitive materials where communities have expressed a preference for controlled access.

### *Tiered, enforceable sanctions linked to national statutory bodies*

A recurring theme in stakeholder consultations was the inadequacy of voluntary compliance mechanisms in contexts where commercial incentives to misuse data are significant. Informants consistently noted that ethical guidelines articulated as ‘dos and don’ts’ without enforcement carry little deterrent effect and serve primarily to provide institutional cover for continued extractive practices. The third key finding is therefore that ethical enforcement requires a tiered sanctions regime backed by national legal authority.

The KLC framework proposes a three-tier sanctions architecture for both individuals and organisations. For individuals, Tier 1 minor breaches trigger formal warnings and mandatory retraining; Tier 2 major breaches trigger permanent revocation of access rights and financial penalties; Tier 3 severe misconduct triggers legal prosecution under national data protection and intellectual property laws. For organisations, Tier 1 non-compliance with reporting standards triggers audit mandates and public notification; Tier 2 contractual and ethical violations trigger financial penalties and termination of licensing agreements; Tier 3 gross misuse and exploitation, including repackaging and selling corpus data as a proprietary product, triggers high-value litigation, permanent blacklisting, and advocacy for national regulatory action.

The critical innovation is the framework’s insistence that enforcement be delegated to existing national statutory bodies rather than handled internally by the governance council. This delegation serves three functions: it ensures enforcement is backed by national law rather than internal policy; it provides legal legitimacy and due process protections that shield the governance council from claims of bias; and it leverages the specialised investigative and legal expertise of established regulatory institutions. The framework identifies the Office of the Data Protection Commissioner as the primary enforcer for data privacy breaches; the Kenya Copyright Board for intellectual property violations including under the Protection of Traditional Knowledge and Cultural Expressions Act (2016); the National Museums of Kenya as guarantor of corpus integrity and cultural heritage protection; the National Computer and Cybercrimes Coordination Committee for technical violations including hacking and malicious data tampering; the National Commission for Science, Technology and Innovation for research ethics violations; and the judiciary as final arbiter for contractual disputes and civil liabilities.

### *Sustainability through sovereign funding and value attribution*

The fourth key finding addresses the tension between two competing imperatives that have troubled previous corpus initiatives: the need for stable, mission-aligned public funding, and the need for mechanisms that ensure commercial value generated from the corpus flows back to contributing communities rather than being captured by third parties.

Many earlier African language corpus initiatives have either remained entirely donor dependent, rendering them vulnerable to shifts in international funding priorities, or have adopted open licensing models that enable commercial exploitation without benefit sharing.

The KLC framework proposes a multichannel sustainability model that diversifies funding sources while embedding benefit sharing as a structural feature of the corpus’s economic architecture. Government funding through the host ministry’s budget and targeted grants from the National Research Fund provides the bedrock of sovereign control and operational continuity. Corporate social investment from telecommunications companies and financial institutions, framed as investment in enabling digital infrastructure, supplements public funding. A structured commercial licensing system generates revenue from technology firms using the corpus for product development, with a significant portion reserved for community benefit sharing. The Universal Service Fund, administered by the Communications Authority of Kenya (2025) with a mandate to support digital inclusion, is identified as a strategic and non-dilutive funding source, on the grounds that the absence of robust local language data constitutes a fundamental barrier to digital inclusion.

The enabling mechanism for community benefit sharing is the proof of attribution model, a technical and ethical system designed to trace data contributions back to source communities across the entire data value chain. This model provides the technical backbone for a royalties mechanism analogous to those that exist in the music and broadcasting industries, allowing communities to receive ongoing payments when their linguistic data is used in commercial products. Financial management is governed by transparency requirements including annual independent audits with publicly accessible unredacted reports, a live public-facing financial dashboard, and a separate annual benefit sharing report documenting how commercial licensing revenue has been distributed to community-led projects.

## Discussion: Governance as the prerequisite for equitable AI

The KLC framework makes a broader theoretical and practical argument: that governance, not algorithms, not compute, and not even data volume, is the foundational prerequisite for equitable AI, and that governance of the foundational data assets that make AI possible is therefore among the most important policy challenges of our time.

This argument runs against two dominant tendencies in the field. The first is a technocratic tendency that treats AI fairness primarily as a modelling challenge: given biased training data, the task is to develop debiasing algorithms, fairness constraints, or evaluation metrics that correct for the bias at the technical level. While such techniques have value, the KLC framework suggests they are at best second order solutions. The structural conditions that produce biased data, namely the absence of community consent, the lack of benefit sharing, and the incentives of informatic capitalism, will continue to generate new and differently biased datasets unless they are addressed at the level of governance. As Birhane (2021a) argued, algorithmic injustice is relational: it is produced by and reproduces the social relations of its context of production. Changing those social relations requires institutional change, not technical adjustment alone.

The second tendency is a liberal tendency that treats participation and openness as sufficient conditions for equity. The KLC framework’s critique of standard DPG definitions is relevant here: openness that is not accompanied by mechanisms for community control, benefit sharing, and enforcement of ethical use conditions can function as a vehicle for appropriation rather than empowerment. The illusion of inclusion created by tokenistic consultation processes, a concept explored in governance scholarship (Geist, 2021), is an example of this dynamic at the governance level: communities are invited to participate in processes that have already structured participation to favour existing power asymmetries. The KLC framework also raises important questions about the relationship between national sovereignty and global AI development. The framework’s insistence on local hosting, sovereign technical stacks, and pro-local bias reflects a recognition that the global AI economy is characterised by significant asymmetries of power and benefit. Countries that allow their most valuable data assets to be incorporated into proprietary models owned by international corporations risk a form of digital dependence that mirrors the extractive relationships of colonial economies. At the same time, the framework is careful not to advocate for digital autarky: the goal is not to exclude Kenyan language data from global AI systems but to ensure that Kenya retains meaningful sovereignty over the terms on which that inclusion occurs.

Three tensions remain unresolved in the framework and merit acknowledgement. The first is the tension between equity and efficiency: the governance model’s emphasis on deep community participation and multistakeholder deliberation may slow decision-making in ways that disadvantage the KLC relative to faster moving commercial data platforms. The framework addresses this through working groups and operational steering committees, but the structural tension is real. The second is the tension between the universalist aspiration of DPG statuses and the particularist logic of pro-local bias: a corpus that privileges Kenyan users is, by definition, not fully public in the universal sense. The framework resolves this tension by arguing that pro-local bias is a temporary corrective measure necessitated by historical inequalities, analogous to affirmative action policies in other domains, and that the long-term goal remains broad access under equitable terms. The third tension is between the aspiration to community custodianship and the practical challenges of building community capacity for sustained, informed participation in technical governance. The framework identifies capacity building as a major practical implication but does not fully specify how this investment will be resourced or sustained over time.

## Implications for policy, practice, and future research

### *Policy implications*

For policymakers in Kenya and comparable contexts, the KLC framework offers a blueprint for operationalising constitutional mandates on cultural rights, linguistic diversity, and digital sovereignty. The framework’s most important policy implication is the case for recognising community-generated language data as a distinct category of intellectual and cultural property requiring specific legal protections beyond those available in standard data protection or copyright law. The Protection of Traditional Knowledge and Cultural Expressions Act (2016) provides an important starting point, but its application to digitally collected language data requires clarification and, in some respects, extension. The development of a Kenya National Data Governance Policy, which commenced in August 2025, presents a critical opportunity to embed these protections in national law and to establish a clear regulatory framework for the governance of linguistic DPI.

The framework also has implications for the governance of other national data assets. If the argument that inclusive, community custodial governance is a prerequisite for equitable DPI is correct, then the model it proposes for language data should inform the design of governance frameworks for other forms of public data infrastructure: health data, agricultural data, environmental data, and financial inclusion data. The principle that communities whose data constitutes public infrastructure should be primary decision-makers in the governance of that infrastructure is not linguistically specific; it is a general principle of data justice.

At the international level, the KLC framework has implications for the design of global AI governance initiatives. The standard DPG definition, as currently operationalised by the DPGA (n.d.), is insufficient for contexts characterised by significant historical inequalities, linguistically diverse communities, and commercially valuable cultural data assets. International bodies including the United Nations and the African Union should consider how the contextual refinements proposed by the KLC framework might be incorporated into global standards for data governance and AI accountability.

### *Practical implications*

For practitioners, including governments, international development organisations, universities, and civil society organisations, seeking to build language data resources without replicating colonial extractive patterns, the KLC framework provides a detailed operational model. Its governance council design, consent protocols, technical architecture, licensing framework, and sustainability model collectively constitute a replicable blueprint that can be adapted to different national contexts and linguistic environments.

The framework’s emphasis on free, prior, and informed consent as an ongoing and dynamic process, rather than a one-time signature at the point of data collection, deserves particular emphasis. The requirement that consent be obtained in accessible forms, that communities retain the right to withdraw consent for future uses, and that all consent documentation be incorporated into data provenance metadata has practical implications for how data collection is organised, resourced, and recorded. These requirements add time and cost to data collection but are essential for building the trust without which sustained community participation is impossible.

The framework also highlights the need for significant investment in building community capacity for participation in technical governance. Current capacity constraints, including limited familiarity with technical data standards, commercial licensing models, and regulatory frameworks, risk perpetuating the very asymmetries that community representation is designed to correct. Capacity building should be understood not as a preparatory activity but as an ongoing dimension of governance itself.

### *Future research directions*

Several important research questions are opened by the KLC framework and require further investigation. The first concerns the longitudinal effectiveness of multistakeholder governance councils in resisting governance capture given the tendency for the most resource-rich and institutionally powerful actors, typically government and industry, to incrementally dominate decision-making processes even in formally equitable structures. Arnstein’s (1969) work suggests that the distance between the formal allocation of power and its practical exercise is often significant. Longitudinal research on the KLC governance council’s decision-making processes will be essential for evaluating whether formal seat allocation translates into substantive influence for language communities. The second concerns the development of value attribution technologies and legal mechanisms capable of transparently tracking data flows and automating benefit sharing at scale. The proof of attribution model proposed in the KLC framework is conceptually coherent but technically challenging to implement, particularly for speech data that may be processed through multiple transformation stages before contributing to a commercial product. Research into data provenance tracking, cryptographic attribution, and smart contract-based royalties mechanisms is urgently needed.

The third concerns the comparative governance of linguistic DPI in other multilingual African contexts, including South Africa, Nigeria, Ethiopia, and Tanzania, where similar tensions between data sovereignty, commercial development, and community rights are being navigated. Comparative research across these contexts would help identify the contextual factors that enable or constrain effective community custodial governance and would contribute to a more generalisable theory of data justice in practice.

## Conclusion

This paper has argued, through the case study of Kenya’s proposed KLC framework, that the governance of linguistic data as DPI is among the most consequential and most under-theorised challenges in contemporary AI policy. The KLC framework’s core contribution is to demonstrate that equitable AI requires equitable data governance: that before the algorithms, before the compute, before even the data itself, there must be governance structures that position language communities as primary custodians of their own linguistic heritage, that distribute the value generated from cultural data assets back to the communities whose expression they represent, and that enforce ethical commitments through mechanisms with genuine legal authority.

The four pillars of the KLC framework, namely multistakeholder governance with deliberate power sharing, a contextually refined DPG definition, tiered enforceable sanctions, and sovereignty compatible sustainability mechanisms, are not merely technical specifications. They are political commitments: commitments to a model of AI development that resists informatic capitalism, that refuses to treat language as a mere raw material, and that insists that the communities whose voices make AI systems possible should be the primary beneficiaries of the value those systems create.

Kenya’s approximately 68 languages represent a repository of human knowledge, expression, and cultural complexity that is irreplaceable and irreducible. The question of how that repository is governed, who decides what is collected, how it is annotated, who can access it, and on what terms, is ultimately a question about what kind of digital future Kenya and the world is building. The KLC framework offers one answer: a future in which the infrastructure of AI is a site of community empowerment rather than community extraction, and in which the governance of language data is understood as an act of cultural sovereignty.

## References

Abebe, R., Birhane, A., Mohamed, S., & Lee, J. (2020). *Narratives and counternarratives on data sharing in Africa.* In Proceedings of the 2020 ACM Conference on Fairness, Accountability, and Transparency (pp. 655-665). ACM. https://doi.org/10.1145/3351095.3372870

Amol, C. J., Chimoto, E. A., Gesicho, R. D., Gitau, A. M., Etori, N. A., Kinyanjui, C., Ndung’u, S., Moruye, L., Ooko, S. O., Kitonga, K., Muhia, B., Gitau, C., Ndolo, A., Wanzare, L. D. A., Kahira, A. N., & Tombe, R. (2024). *State of NLP in Kenya: A survey*. arXiv. https://doi.org/10.48550/arXiv.2410.09948

Arnstein, S. R. (1969). *A ladder of citizen participation.* Journal of the American Institute of Planners, 35(4), 216-224. https://doi.org/10.1080/01944366908977225

Aroonmanakun, W., Tansiri, K., & Nittayanuparp, P. (2009). *Thai National Corpus: A progress report. In H. Riza & V. Sornlertlamvanich (Eds.),* Proceedings of the 7th Workshop on Asian Language Resources (ALR7) (pp. 153–160). Association for Computational Linguistics. https://aclanthology.org/W09-3422/

Azunre, P., Osei, S., Addo, S., Adu-Gyamfi, L. A., Moore, S., Adabankah, B., Opoku, B., Asare-Nyarko, C., Nyarko, S., Amoaba, C., Appiah, E. D., Akwerh, F., Lawson, R. N. L., Budu, J., Debrah, E., Boateng, N., Ofori, W., Buabeng-Munkoh, E., Adjei, F., Ampomah, I. K. E., Otoo, J., Borkor, R., Mensah, S. B., Mensah, L., Marcel, M. A., Amponsah, A. A., & Hayfron-Acquah, J. B. (2021). *NLP for Ghanaian languages.* arXiv. https://doi.org/10.48550/arXiv.2103.15475

Birhane, A. (2021a). *Algorithmic injustice: A relational ethics approach.* Patterns, 2(2), Article 100205. https://doi.org/10.1016/j.patter.2021.100205

Birhane, A. (2021b). *The impossibility of automating ambiguity.* Artificial Life, 27(1), 44-61. https://doi.org/10.1162/artl_a_00336

Bird, S. (2020). *Decolonising speech and language technology. In Proceedings of the 28th International Conference on Computational Linguistics* (pp. 3504-3519). International Committee on Computational Linguistics. https://www.aclweb.org/anthology/2020.coling-main.313

BNC Consortium. (2007). *The British National Corpus, XML edition [Dataset].* Oxford Text Archive. https://www.natcorp.ox.ac.uk/

Cameron, D., Frazer, E., Harvey, P., Rampton, M. B. H., & Richardson, K. (1992). *Researching language: Issues of power and method.* Routledge.

Christen, K. (2012). *Does information want to be free? Indigenous knowledge and the ethics of digital archives.* International Journal of Communication, 6, 2870-2893. https://ijoc.org/index.php/ijoc/article/view/1618

Communications Authority of Kenya. (2025). *Fourth quarter sector statistics report for the financial year 2024/2025 (1st April - 30th June 2025).* https://www.ca.go.ke/sites/default/files/2025-09/Sector%20Statistics%20Report%20Q4%202024-2025_1.pdf

Deutsche Gesellschaft fur Internationale Zusammenarbeit. (2023). *Artificial intelligence practitioners guide Kenya.* BMZ Digital. https://www.bmz-digital.global/wp-content/uploads/2023/04/GIZ-2023-Artificial-Intelligence-Practicioners-Guide-Kenya.pdf

Digital Public Goods Alliance. (n.d.). *Digital public goods standard.* https://digitalpublicgoods.net/standard/

Franklin, S. (2021). *The digitally disposed: Racial capitalism and the informatics of value.* University of Minnesota Press.

Furbee, N. L. (2010). *Language documentation: Theory and practice.* In L. A. Grenoble & N. L. Furbee (Eds.), Language documentation: Practice and values (pp. 3-24). John Benjamins.

Gebru, T., Morgenstern, J., Vecchione, B., Vaughan, J. W., Wallach, H., Daume, H., III, & Crawford, K. (2021). Datasheets for datasets. Communications of the ACM, 64(12), 86-92. https://doi.org/10.1145/3458723

Geist, M. (2021, February). *Afraid to lead: Canada’s approach to artificial intelligence policy.* Michael Geist. https://www.michaelgeist.ca/2021/02/afraid-to-lead/

Harrison, K. D. (2007). *When languages die: The extinction of the world’s languages and the erosion of human knowledge.* Oxford University Press.

Hinrichs, E., & Krauwer, S. (2014). *The CLARIN research infrastructure: Resources and tools for eHumanities scholars.* In N. Calzolari et al. (Eds.), Proceedings of the Ninth International Conference on Language Resources and Evaluation (LREC’14) (pp. 1525–1531). European Language Resources Association. https://aclanthology.org/L14-1356/

Ide, N., & Suderman, K. (2004). *The American National Corpus first release.* In Proceedings of the Fourth International Conference on Language Resources and Evaluation (LREC’04) (pp. 1681–1684). European Language Resources Association. https://cs.vassar.edu/~ide/papers/LREC2004-ANC.pdf

KenCorpus Consortium. (2025). *Africa Next Voices: Pilot data collection in Kenya [Dataset].* Hugging Face. https://huggingface.co/datasets/MCAA1-MSU/anv_data_ke

Kenya Copyright Board. (2016). *The Protection of Traditional Knowledge and Cultural Expressions Act, 2016.* Republic of Kenya.

Kukutai, T. (2024, April 4). *How Indigenous communities in New Zealand are protecting their data.* Science, 384(6691), 34-35. https://doi.org/10.1126/science.ado9299

Lane, P. (2011). *The power of representation: Archaeology, epistemology, and ethics.* In J. O. Young & C. G. Brunk (Eds.), The ethics of cultural appropriation (pp. 120-143). Wiley-Blackwell.

Mbogho, A., Awuor, Q., Kipkebut, A., Oloo, V., & Wanzare, L. (2025). *Building low resource African language corpora: A case study of Kidawida, Kalenjin and Dholuo.* arXiv. https://doi.org/10.48550/arXiv.2501.11003

Mozilla Foundation. (2026). *Kenya Language Corpus governance framework version* 1 [Unpublished technical report]. Produced for Deutsche Gesellschaft fur Internationale Zusammenarbeit GmbH.

Nekoto, W., Marivate, V., Matsila, T., Fasubaa, T., Fagbohungbe, T., Akinola, S. O., Muhammad, S. H., Kabongo, E., Osei, S., Zgank, A., & Bashir, A. (2020). *Participatory research for low resourced machine translation: A case study in African languages.* In Findings of the Association for Computational Linguistics: EMNLP 2020 (pp. 2144-2160). Association for Computational Linguistics. https://doi.org/10.18653/v1/2020.findings-emnlp.195

Okorie, C., & Omino, M. (2025). *Addressing inequitable openness in licences for sharing African data and datasets through the Nwulite Obodo Open Data Licence.* Law, Technology and Humans, 7(1). https://doi.org/10.5204/lthj.4001

Republic of Kenya. (2010). The Constitution of Kenya. National Council for Law Reporting.

Republic of Kenya. (2019). Data Protection Act No. 24 of 2019. Kenya Gazette Supplement No. 175.

Republic of Kenya. (2023). Languages of Kenya policy. State Department for Culture, the Arts and Heritage, Ministry of Gender, Culture, the Arts and Heritage.

Republic of Kenya. (2025). National AI strategy 2025-2030. Ministry of ICT and Digital Economy.

Reppen, R., & Ide, N. (2004). *The American National Corpus: An overview and the first release.* Journal of English Linguistics, 32(2), 105–113. https://doi.org/10.1177/0075424204264856
countries remain marginal participants in global AI production systems, relying heavily on imported technologies, external

Reppen, R. (2022). *Building a corpus: What are key considerations? In A. O’Keeffe & M. McCarthy (Eds.),* The Routledge handbook of corpus linguistics (2nd ed., pp. 13-20). Routledge.

Wanjawa, B., Wanzare, L., Indede, F., McOnyango, O., Ombui, E., & Muchemi, L. (2023). *Kencorpus: A Kenyan language corpus of Swahili, Dholuo and Luhya for natural language processing tasks.* Journal for Language Technology and Computational Linguistics, 36(2), 1-27. https://doi.org/10.21248/jlcl.36.2023.231

Webb, V., & Kembo-Sure, E. (Eds.). (2000). *African voices: An introduction to the languages and linguistics of Africa.* Oxford University Press.